\documentclass[11pt]{article}
\usepackage[margin=.92in]{geometry}
\usepackage{amsmath,amssymb,amsthm,needspace,tikz,hyperref}
\usetikzlibrary{arrows.meta,decorations.pathreplacing}
\definecolor{reportblue}{HTML}{205777}
\tikzset{
  report label/.style={draw=reportblue,fill=reportblue!7,rounded corners=2pt,
  minimum width=6.5mm,minimum height=5.5mm,inner sep=1pt},
  guide/.style={densely dotted,black!55},
  move/.style={-{Stealth[length=2mm]},thick,reportblue}
}
\hypersetup{hidelinks,pdftitle={Separating words with n\^1/4 states.}}
\newtheorem{theorem}{Theorem}
\newtheorem{lemma}[theorem]{Lemma}
\theoremstyle{definition}
\newtheorem{definition}[theorem]{Definition}
\theoremstyle{remark}
\newtheorem*{remark}{Remark}
\newcommand{\lam}{\lambda}
\newcommand{\lean}[1]{\texttt{\detokenize{#1}}}
\DeclareUnicodeCharacter{2115}{\ensuremath{\mathbb N}}
\DeclareUnicodeCharacter{211D}{\ensuremath{\mathbb R}}
\DeclareUnicodeCharacter{2203}{\ensuremath{\exists}}
\DeclareUnicodeCharacter{2200}{\ensuremath{\forall}}
\DeclareUnicodeCharacter{2227}{\ensuremath{\wedge}}
\DeclareUnicodeCharacter{2228}{\ensuremath{\vee}}
\DeclareUnicodeCharacter{00AC}{\ensuremath{\neg}}
\DeclareUnicodeCharacter{2192}{\ensuremath{\to}}
\DeclareUnicodeCharacter{2264}{\ensuremath{\le}}
\DeclareUnicodeCharacter{2260}{\ensuremath{\ne}}
\DeclareUnicodeCharacter{2208}{\ensuremath{\in}}
\DeclareMathOperator{\tr}{tr}
\DeclareMathOperator{\word}{word}
\newcommand{\cE}{\mathcal E}
\newcommand{\cD}{\mathcal D}
\newcommand{\cC}{\mathcal C}
\newcommand{\tV}{\widetilde V}
\newcommand{\tW}{\widetilde W}
\title{Separating words with $O(n^{1/4+o(1)})$ states.}
\author{Gabriel Bathie}
\date{}
\begin{document}
\maketitle
\begin{abstract}
  For any two distinct binary words of length $n$ we construct a
  deterministic finite automaton with $O(n^{1/4}\log^8 n)$ states that
  accepts exactly one of them. This improves the polynomial exponent
  from $1/3$ to $1/4$. Chase records the occurrences of a short binary
  word and separates the inputs by a power moment of the occurrence
  times. We apply this idea twice. The occurrences form a stream of
  reports, and we look for a second pattern in that stream. The two
  levels of spacing reduce the size of the clock that the moment argument
  needs. The second pattern can span up to $2\lceil n^{1/4}\rceil$
  reports. We use short counter programs to select a trace of
  $O(\log^3 n)$ reports whose timed matches still have different counts
  on the two inputs. Even when matches overlap, following one token
  through permutations of the scanner cells gives a tally that
  separates the inputs. The proof is formalized in Lean~4.
\end{abstract}

\paragraph{A note on how this paper was written.}
The results in this paper were obtained by ChatGPT Astra~6.2.
The author has checked the
high-level argument and the statement of the formalized theorem, but
not every detail of the proof.
More details on this result was obtained in Appendix~\ref{app:history} (written by
the author).

\section{Introduction}\label{sec:intro}
A deterministic finite automaton (DFA) \emph{separates} two words if it
accepts exactly one of them. The separating words problem asks for the
least number of states that suffices to separate every pair of distinct
binary words of length $n$. Words of different lengths can be separated
with $O(\log n)$ states by counting the length modulo a small
prime~\cite{goralcik}, so equal lengths are the essential case.

Goral\v{c}\'ik and Koubek~\cite{goralcik} proved the bound $o(n)$.
Robson~\cite{robson} improved it to $O(n^{2/5}(\log n)^{3/5})$, and
Chase~\cite{chase} to $O(n^{1/3}\log^7 n)$. Xu's elementary
proof~\cite{xu} gives $O(n^{1/3}(\log n)^{7/3})$, and a preprint of
Kazana~\cite{kazana} gives $O(n^{1/3}\log^2 n)$. On the lower-bound
side, Demaine et al.~\cite{demaine} give pairs of equal length
requiring $\Omega(\log n)$ states. Howe et al.~\cite[Theorem~1.1]{howe}
claim a lower bound of $(1-o(1))\log n\log\log n$ for unrestricted
DFAs. We prove the following upper bound.

\begin{theorem}\label{main}
  There is an absolute constant $C$ such that for every $n$ and distinct
  $x,y\in\{0,1\}^n$ some complete binary DFA accepting exactly one of
  $x,y$ has at most $C n^{1/4}(\log(2n+2))^8$ states.
\end{theorem}

The first marker and the use of separated moments follow Chase, with
Xu's polynomial method for the moment estimate. The new ingredients are
a second marker in the stream of occurrences of the first, a clock
that controls collisions at every scale of the second marker, and the
construction of a short timed trace whose match counts separate the inputs.
Section~\ref{sec:overview} outlines the argument and
Sections~\ref{sec:starts}--\ref{sec:states} prove
Theorem~\ref{main}. Section~\ref{sec:lean} describes the Lean
formalization.

\section{Overview}\label{sec:overview}
We may use both words $x,y$ to design the automaton. Once built, it
reads its input from left to right. Our strategy is to find a pattern
with different occurrence counts in $x$ and $y$. Even a modular count
separates them if the modulus does not divide the difference. The cost
lies in recognizing which occurrences to count.

\subsection{Chase's cube-root argument}
A \emph{marker} is a short word whose occurrences we record. For example,
$001$ ends at positions $3,6$ in $0010011$ and at positions $3,7$ in
$0011001$. Both words contain two copies. Counting just the copies
ending at an even position separates them.

Chase obtains such a discrepancy for an arbitrary pair by choosing a
marker at the first differing bit. The two windows ending there have the
same prefix and different last bits. A periodicity argument of
Robson shows that one window has a long least period, so its occurrences
are far apart. Its sets of end positions $A$ and $B$ on the two inputs
differ at the chosen bit. When the spacing is of order $n^{1/3}$, Chase
proves that the sets differ on a moment of low degree $j$:
\[
  Z=\sum_{a\in A}a^j-\sum_{b\in B}b^j\ne0.
\]
Choose a prime $p$ that does not divide $Z$. If $A$ and $B$ had equal
counts in every residue class modulo $p$, their moments would agree
modulo $p$. Hence one clock phase selects a class with different
counts, just as the even phase does in the example.

Choosing $p$ at least as large as the marker length makes the candidate
windows ending at that phase disjoint. The clock tells the automaton
which bit of the marker to check, and one flag records whether the
window has matched so far. Counting completed matches modulo a second
small prime gives Chase's bound~\cite[Theorems 1--2, Lemma 4.1 and
Proposition 5.3]{chase}. Chase obtains the moment estimate by complex
analysis. We use the elementary Chebyshev polynomial method of
Xu~\cite[Section 3]{xu}. For spacing $k$, the resulting clock costs
$\sqrt{n/k}$ up to logarithmic factors. Balancing this cost with the
marker length $O(k)$ gives $k$ of order $n^{1/3}$.

\subsection{A second marker in the report stream}
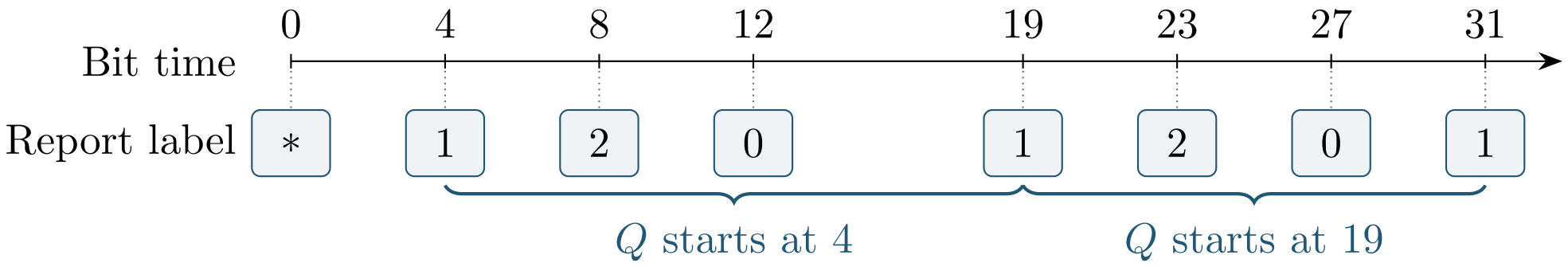
\begin{figure}[htbp]
  \centering
  \begin{tikzpicture}[x=0.32cm,y=1cm,font=\small]
    \node[anchor=east] at (-1,0) {Bit time};
    \node[anchor=east] at (-1,-.68) {Report label};
    \draw[-{Stealth[length=2mm]}] (0,0) -- (33,0);
    \foreach \t/\lab in {0/\ast,4/1,8/2,12/0,19/1,23/2,27/0,31/1}{
      \draw (\t,.06) -- (\t,-.06);
      \node[above] at (\t,.06) {$\t$};
      \draw[guide] (\t,-.08) -- (\t,-.40);
      \node[report label] at (\t,-.68) {$\lab$};
    }
    \foreach \a/\b/\start in {4/19/4,19/31/19}{
      \draw[reportblue,thick,decorate,decoration={brace,mirror,amplitude=4pt}]
      (\a,-1.03) -- (\b,-1.03)
      node[midway,below=5pt] {$Q$ starts at $\start$};
    }
  \end{tikzpicture}
  \caption{Two markers on the input \((0001)^3\,0000001\,(0001)^3\).
    Each real report gives the end time of an occurrence of \(0001\)
    modulo \(3\). The star marks the time-zero report. The two copies of \(Q=1201\) share
    the report at time \(19\). Their starts are three report indices apart
  and \(15\) bits apart.}
  \label{fig:markers}
\end{figure}

To obtain wider spacing, we apply the marker argument a second time.
Each occurrence of the binary marker emits a \emph{report} labelled by
its end time modulo a small prime. The sequence of labels is itself a
word, in which we choose a second marker. If reports are at least $k$
bits apart and starts of the second marker are at least $h$ reports
apart, those starts are at least $kh$ \emph{bits} apart.
Figure~\ref{fig:markers} shows both coordinates for two overlapping
copies.

Copies of the second marker with the same labels can still have
different timestamps. Small-prime tests on the gaps between successive
reports control this. For example, two copies with report times
$(10,16,24)$ and $(30,36,44)$ have the same gaps $(6,8)$, and every
gap test treats them alike. Moving the last report to $45$ changes the
second gap, which even a parity test detects. We choose the gap primes
so that the inputs still differ and each surviving copy agrees with a
reference copy on all but $O(\log n)$ gaps.

\subsection{Why the three costs add}
Let the binary marker have length $2k$ and the second marker at most
$2h$ reports. The state bound is
\[
  \widetilde O\!\left(k+h+\sqrt{n/(kh)}\right),
\]
where $\widetilde O$ suppresses logarithmic factors in $n$. The first
term pays for reading the bits. The other two come from the two jobs of
a single clock, for which we can choose a prime
$p=\widetilde O(h+\sqrt{n/(kh)})$.
\begin{itemize}
  \item \emph{Reading the binary marker costs $k$.} The reader stores
    the current phase and the length of the longest partial match that
    can finish at a phase used by the scanner. For each positive length,
    each possible finish phase determines the current phase. Thus each
    length adds only polylogarithmically many states (Lemma~\ref{reader}).
  \item \emph{Controlling collisions in every block costs $h$.}
    In a reference copy of the second marker, call two reports a
    collision if their times agree modulo $p$. Weight each collision by
    the reciprocal of its distance in report indices. The clock makes
    their total weight less than $1/8$ (Lemma~\ref{clock}). In any
    contiguous block of $L$ reports each collision contributes more than
    $1/L$, so the block contains fewer than $L/8$ colliding pairs.
  \item \emph{Distinguishing the start times costs $\sqrt{n/(kh)}$.}
    Write $Z$ for the nonzero moment discrepancy. At spacing $kh\le n$,
    Lemma~\ref{moment} gives $\log|Z|=\widetilde O(\sqrt{n/(kh)})$.
    We choose the same $p$ so that $p\nmid Z$ (Lemma~\ref{clock}).
\end{itemize}
Setting $k=h=\lceil n^{1/4}\rceil$ makes all three of order $n^{1/4}$.

\subsection{From a long marker to a short counting test}
The second marker can contain $2h$ reports. Storing a position in it
while running the binary reader would multiply two quarter-power costs.
For separation we only need a family of report intervals whose counts
differ on the two inputs. We can therefore relax the tests for a copy,
admitting other intervals, provided we can still select a family with
unequal counts.
\begin{enumerate}
  \item Append the clock residue to every report label. Among the copies
    passing the gap tests, some word of these enriched labels has
    different counts on the two inputs. Near the middle of every block
    of this word is a letter that occurs only $O(\log n)$ times in the block
    (Section~\ref{sec:clock}). That occurrence can be identified by
    counting copies of its letter.
  \item Use the occurrence as a pivot. Two words that agree on the
    number of pivot letters but differ somewhere must differ on one side
    of the chosen occurrence. Recursing on that side gives a short
    counter program, called a \emph{probe}
    (Section~\ref{sec:compression}). Only $O(\log n)$ probes are needed
    to preserve a difference between the inputs. The reports that
    change these probes form a short subsequence, the \emph{trace}.
    The probes keep the endpoints of the selected gap tests. Grouping
    intervals by their trace and by the time gaps modulo small primes
    gives one short timed test with unequal counts (Section~\ref{sec:trace}).
  \item Turn one trace into a scanner. Its moves extend to permutations
    of a small set of cells, even with timing checks. Put one token in
    each cell. Modulo a small prime, the tokens' tallies sum to the
    number of matches, including overlapping ones. Some token therefore
    has different tallies on the two inputs (Section~\ref{sec:scanner}).
\end{enumerate}

\subsection{Notation}
The following symbols keep their meaning throughout.
\begin{center}\small
  \begin{tabular}{@{}ll@{}}
    Symbol & Meaning \\ \hline
    $k,h,H=kh$ & spacing of reports, of marker starts in reports, and in bits\\
    $\lam,\ell$ & $\log(2n+2)$ and $\lfloor\log_2(n+1)\rfloor+1$\\
    $w$ & binary marker, of length $2k$\\
    $N$ & common length of the two report streams\\
    $q_0$ & label prime\\
    $Q$, $m$ & second marker and its length, $m\le 2h$\\
    $t_1<\dots<t_m$ & timestamps of the designated copy of $Q$\\
    $q_1,\dots,q_{m-1}$ & gap primes, all in $(\Gamma_0,\Gamma]$ with $\Gamma=16\Gamma_0$\\
    $r$, $R=2r$ & bound on translated pieces, bound on pivot multiplicity\\
    $A,B$ & start times of passing copies on $x$ and on $y$\\
    $Z$ & moment discrepancy of $A,B$\\
    $p$ & clock prime\\
    $V$ & selected descriptor word, of length $m$\\
    $D_0$ & bound on probe depth\\
    $M=2N^2$ & bound on the number of report intervals\\
    $S$, $\cD$ & selected family of probes and its alphabet\\
    $U=u_1\cdots u_s$ & trace word\\
    $\mu_e,v_e$ & modulus and residue of the timing test on edge $e$ of $U$\\
    $F_j$ & guard at stage $j$\\
    $P$ & tally prime
  \end{tabular}
\end{center}

\section{Separated start times}\label{sec:starts}
Assume $n\ge1$ and fix positive integers $k,h$. Put $H=kh$,
$\lam=\log(2n+2)$ and $\ell=\lfloor\log_2(n+1)\rfloor+1$. A set of
integers is \emph{$g$-separated} if any two distinct elements differ by
at least $g$. This section produces two different $H$-separated sets of
times, one from each input, and a power moment on which they differ.

\subsection{Two elementary tools}
We use the Chebyshev bounds on $\vartheta(u)=\sum_{q\le u}\log q$, with
the sum over primes: for all sufficiently large $u$,
\begin{equation}\label{eq:chebyshev}
  (\log 2)u/2\le\vartheta(u)\le(\log4)u .
\end{equation}

\begin{lemma}[Prime nondivisor]\label{nondivisor}
  For every nonzero integer $a$ and every $c\ge0$ there is a prime $q>c$
  with $q\nmid a$ and $q=O(1+c+\log|a|)$.
\end{lemma}
\begin{proof}
  By~\eqref{eq:chebyshev} there is $u=O(1+c+\log|a|)$ with
  $\vartheta(u)>\vartheta(c)+\log|a|$. The product of the primes in
  $(c,u]$ then exceeds $|a|$, so one of them does not divide $a$.
\end{proof}

A word $v$ has \emph{period} $u\ge1$ if $v_i=v_{i+u}$ whenever both
positions exist.

\begin{lemma}[A window without short periods]\label{window}
  Let $g\ge1$, and let two words of length $2g$ over any alphabet agree
  in their first $2g-1$ positions and differ in the last. Then one of
  them has no period smaller than $g$. In any sequence, two distinct
  occurrences of that word start at least $g$ positions apart.
\end{lemma}
\begin{proof}
  Number positions from zero and put $e=2g-1$. Suppose the two words
  have periods $u,v<g$ respectively. Follow the positions
  \[
    e,\quad e-u,\quad e-u-v,\quad e-v,\quad e ,
  \]
  taking the four steps in the first, second, first and second word.
  Each step preserves the letter. The three intermediate positions lie
  in $[1,e)$, where the words agree. The two last letters would then be
  equal. For the second assertion, two occurrences at distance less
  than $g$ overlap and give the word a period smaller than $g$.
\end{proof}

\subsection{The binary marker}
If $x,y$ first differ among the first $2k$ bits, a DFA that reads the
bit at that position separates them with $O(k)$ states. Otherwise apply
Lemma~\ref{window} with $g=k$ to the two windows of length $2k$ ending
at the first difference. Let $w$ be a window without period smaller
than $k$. On each input the end times of the occurrences of $w$ are
$k$-separated, and exactly one input has an occurrence ending at the
first difference.

If the two inputs contain different numbers of occurrences of $w$,
combine a prefix matcher for $w$ with a counter modulo a prime that
does not divide the difference of the counts. By
Lemma~\ref{nondivisor} this separator has $O(k\lam)$ states.
From now on we assume that the counts are equal.

\subsection{The report stream and the second marker}
\begin{definition}[Reports]\label{def:reports}
  Each occurrence of $w$ in an input emits a \emph{real report}. Its
  \emph{timestamp} is the number of input bits read when the occurrence
  ends. The \emph{stream} of an input consists of a \emph{special
  report} with timestamp zero followed by its real reports in order.
  The \emph{index} of a report is its position in the stream.
\end{definition}

Both streams have the same length $N\le n+1$. Real timestamps are at
least $2k$, and timestamps on one stream are $k$-separated. Since
exactly one input reports at the first difference, there is a first
index $i$ at which the timestamps of the two streams differ. By
Lemma~\ref{nondivisor} some prime $q_0=O(\lam)$ does not divide their
difference. The \emph{label} of a real report is its timestamp modulo
$q_0$, and the special report has its own label. The two streams now
agree in labels and timestamps before index $i$ and have different
labels at $i$.

In each stream take the block of labels that ends at index $i$ and has
length $2h$, or that starts at index $0$ if $i<2h-1$. The two blocks
start at the same index before $i$, hence at the same timestamp.
They agree except in their last label. Choose the second marker $Q$
among them as follows.
\begin{itemize}
  \item If the blocks start at index $0$, let $Q$ be the block of the
    first stream. It contains the special label, so a copy of $Q$ can
    only start at time zero.
  \item Otherwise apply Lemma~\ref{window} with $g=h$ and let $Q$ be a
    block without period smaller than $h$. Copies of $Q$ on a stream
    start at least $h$ indices apart. They consist of real reports, so
    their start times are $H$-separated.
\end{itemize}

\begin{definition}[Copies]\label{def:copies}
  A \emph{copy} of $Q$ is a block of consecutive reports on either
  stream whose labels spell $Q$. Its \emph{start time} is the timestamp
  of its first report. Let $m\le2h$ be the length of $Q$. The
  \emph{designated copy} is the block chosen above, with timestamps
  $t_1<\cdots<t_m$.
\end{definition}

In both cases the start times of the copies on each stream are
$H$-separated. The other stream has no copy starting at time $t_1$.
Indeed timestamps increase along a stream and the streams agree
before $i$, so such a copy would be the other block, which is not a
copy of $Q$.

\subsection{Filtering changes in the gaps}
Put $\Gamma_0=\Gamma_*+\ell$ and $\Gamma=16\Gamma_0$, where
$\Gamma_*\ge16$ is an absolute constant so large
that~\eqref{eq:chebyshev} holds for $u\ge\Gamma_*$. For $1\le j<m$ we
will choose a \emph{gap prime} $q_j\in(\Gamma_0,\Gamma]$. Two
timestamps $\tau<\tau'$ \emph{pass test $j$} if
\[
  \tau'-\tau\equiv t_{j+1}-t_j \pmod{q_j}.
\]
A copy with timestamps $\tau_1<\cdots<\tau_m$ passes test $j$ if
$\tau_j,\tau_{j+1}$ do. It is \emph{passing} if it passes all $m-1$
tests. Let $A$ and $B$ be the sets of start times of the passing
copies on the streams of $x$ and $y$. Put $r=1+\lfloor\log_2(2N)\rfloor$.

\begin{lemma}[Gap filtering]\label{gap-filter}
  The gap primes $q_1,\dots,q_{m-1}$ can be chosen so that the following
  hold.
  \begin{enumerate}
    \item The sets $A,B\subseteq\{0,\dots,n\}$ are distinct and
      $H$-separated.
    \item The slots $1,\dots,m$ of every passing copy split into at most
      $r$ blocks of consecutive slots, on each of which its timestamps
      are a translate of the designated timestamps.
  \end{enumerate}
\end{lemma}
\begin{proof}
  Call gap $j$ of a copy \emph{changed} if
  $\tau_{j+1}-\tau_j\ne t_{j+1}-t_j$. The difference $\gamma$ of the two
  gaps then satisfies $0<|\gamma|\le n$. At most half of the primes in
  $(\Gamma_0,\Gamma]$ divide $\gamma$. Indeed, by~\eqref{eq:chebyshev}
  their total log weight is at least $6(\log 2)\Gamma_0$ and each has log
  weight at most $2\log\Gamma_0$, so there are at least
  $3(\log 2)\Gamma_0/\log\Gamma_0$ of them. At most
  $\log n/\log\Gamma_0$ of them divide $\gamma$, and
  $\log n\le(\log 2)\Gamma_0$.

  Give each copy on either stream weight one and process the gaps in
  order. At gap $j$, a copy whose gap is unchanged keeps its weight. A
  copy whose gap is changed has its weight doubled if it passes test $j$
  and set to zero otherwise. For a uniformly random prime the expected
  total weight does not increase, so we can fix $q_j$ such that it does
  not increase. At the end a passing copy with $a$ changed gaps has
  weight $2^a$, and the total is at most the initial total $2N$. Hence
  $a\le\log_2(2N)$. Cutting the copy at its changed gaps gives at most
  $r$ blocks, and the offset from the designated timestamps is constant
  across unchanged gaps.

  The designated copy is passing, and the other stream has no copy
  starting at $t_1$. Hence $A\ne B$. Both are subsets of $H$-separated
  sets.
\end{proof}

\subsection{From spacing to a nonzero moment}
\begin{lemma}[A moment that distinguishes the start sets]\label{moment}
  Let $A,B\subseteq\{0,\ldots,n\}$ be distinct $H$-separated sets, where
  $n\ge1$. If positive integers $d,b$ satisfy $d^2H\ge n$ and
  $2^b>(n+1)^2$, then for some $0\le j\le db+1$,
  \[
    \sum_{t\in A}t^j-\sum_{t\in B}t^j\ne0 .
  \]
  Here $t^0=1$, including at $t=0$.
\end{lemma}
\begin{proof}
  Cancel common points and let $a$ be the least remaining time. Give the
  remaining points weight $+1$ if they lie in $A$ and $-1$ if they lie in
  $B$. The set containing $a$ has no point in $(a,a+H)$ and the other has
  at most one. Let $u$ be that exceptional point if it exists, and $a+1$
  otherwise. Either way $a<u\le n+1$.

  With the Chebyshev polynomial $T_d$ put
  \[
    G(t)=(u-t)\left[T_d\!\left(1+\frac Hn-\frac{2(t-a)}n\right)\right]^b.
  \]
  For $z\ge0$ we have $T_d(1+z)\ge1+d^2z$. Indeed, by the recurrence
  $T_{i+1}=2(1+z)T_i-T_{i-1}$ the first difference $T_1-T_0$ equals $z$,
  and each later difference exceeds the preceding one by
  $2zT_i(1+z)\ge2z$. Hence $|G(a)|\ge2^b$. The exceptional term vanishes.
  For $a+H\le t\le n$ the argument of $T_d$ lies in $[-1,1]$, where
  $|T_d|\le1$. These terms have absolute sum at most $(n+1)^2$, since
  there are at most $n+1$ of them and $|u-t|\le n+1$. The weighted sum of
  $G$ is therefore nonzero. Since $\deg G\le db+1$, the weighted sum of
  some monomial $t^j$ with $j\le db+1$ is nonzero.
\end{proof}

Apply Lemma~\ref{moment} to the sets $A,B$ of Lemma~\ref{gap-filter}
with $b=2\ell$ and with an integer $d$ satisfying $d^2H\ge n$, chosen in
Section~\ref{sec:states}. Fix the resulting degree $j$ and put
\begin{equation}\label{eq:Z}
  Z=\sum_{t\in A}t^j-\sum_{t\in B}t^j\ne0,
  \qquad |Z|\le(n+1)^{j+1}\le(n+1)^{2d\ell+2}.
\end{equation}
The bound holds because both sums are nonnegative and at most
$(n+1)\,n^j$.

\section{One clock at all distances}\label{sec:clock}
The clock prime $p$ must not divide $Z$, and it must give few equal
residues in every block of the designated timestamps
$t_1<\cdots<t_m$. To control all blocks at once, weight a pair of equal
residues by the reciprocal of its index distance:
\[
  \chi_p=\sum_{\substack{i<i'\\p\,\mid\, t_{i'}-t_i}}\frac1{i'-i}.
\]
\begin{lemma}[One prime for all block lengths]\label{clock}
  There is a prime $p>q_0$ with $p\nmid Z$ and $\chi_p<1/8$ such that
  \[
    p=O\big(1+q_0+\log|Z|+m(1+\log m)\lam\big).
  \]
\end{lemma}
\begin{proof}
  Summing over all primes and factoring each difference $t_{i'}-t_i\le n$
  gives
  \[
    \sum_p \chi_p\log p
    \le \log(n+1)\sum_{a=1}^{m-1}\frac{m-a}{a}
    \le m(1+\log m)\lam .
  \]
  The primes with $\chi_p\ge1/8$ therefore have total log weight at most
  eight times this bound. Apply Lemma~\ref{nondivisor} to the product of
  $Z$ and those primes, with cutoff $q_0$.
\end{proof}

\begin{definition}[Descriptors]
  The \emph{descriptor} of a report is the pair of its label and its
  timestamp modulo $p$. The \emph{descriptor word} of a block of
  consecutive reports is the sequence of its descriptors.
\end{definition}

Since $p\nmid Z$, some residue class modulo $p$ contains different
numbers of elements of $A$ and of $B$. Group the passing copies that
start in this class by their descriptor words. One word $V$ occurs with
different multiplicities on the two streams. The first descriptor of
$V$ determines the start residue, so every passing copy with descriptor
word $V$ starts in the class. We have shown:
\begin{equation}\label{eq:V}
  \text{the two streams contain different numbers of passing copies with
  descriptor word $V$.}
\end{equation}

The prime $p$ was chosen for the designated copy, whereas $V$ may come
from another passing copy. The second part of Lemma~\ref{gap-filter}
transfers the collision bound to $V$ one translated block at a time.

\begin{lemma}[A pivot of low multiplicity]\label{pivot}
  Put $R=2r$. Every nonempty contiguous subword $W$ of $V$ has a slot
  whose descriptor occurs at most $R$ times in $W$, such that the parts
  of $W$ strictly to the left and to the right of the slot each have
  length at most $3|W|/4$.
\end{lemma}
\begin{proof}
  Fix a passing copy with descriptor word $V$, let $I$ be the set of
  slots of $W$, and put $L=|I|$. Mark a slot $i\in I$ if
  $t_{i'}\equiv t_i\pmod p$ for some later slot $i'\in I$. Each such
  pair contributes more than $1/L$ to $\chi_p$. Hence fewer than $L/8$
  slots are marked, and the designated timestamps of the unmarked slots
  are distinct modulo $p$.

  By Lemma~\ref{gap-filter} the copy splits into at most $r$ blocks on
  which its timestamps are translates of the designated ones. Within a
  block the unmarked slots therefore have distinct descriptors, so every
  descriptor occupies at most $r$ unmarked slots of $I$. A descriptor
  occupying more than $R$ slots of $I$ has more than half of them
  marked. Such descriptors occupy fewer than $L/4$ slots in all.

  Discard $\lfloor L/4\rfloor$ slots at each end of $I$. At least $L/2$
  slots remain, so the descriptor of one of them occurs at most $R$
  times in $W$. Each side of this slot has length at most
  $L-1-\lfloor L/4\rfloor\le3L/4$.
\end{proof}

\section{Short tests for descriptor words}\label{sec:compression}
Lemma~\ref{pivot} supplies a letter whose occurrences can be counted
cheaply. The rank of an occurrence selects which part of the word to
test next. For example, to count the letters $b$ before the second $a$,
use an outer counter for $a$ and an inner one for $b$. On $babacb$ they
finish at $(2,2)$, and the final $c,b$ change neither counter.

\Needspace{10\baselineskip}
\begin{definition}[Probe]\label{def:probe}
  A \emph{probe} is a program of one of two kinds, read on a word of
  descriptors from left to right.
  \begin{itemize}
    \item A \emph{counting probe} for a letter $c$ has one counter, which
      counts the occurrences of $c$.
    \item A \emph{branching probe} specifies a letter $c$, a rank
      $\rho\ge0$, a side and a child probe. Its outer counter counts the
      occurrences of $c$. The child reads only the letters strictly on
      the specified side of occurrence number $\rho$ of $c$, numbering
      occurrences from zero. Thus a left child reads a letter if the
      outer counter is at most $\rho$ beforehand and the letter is not
      occurrence number $\rho$ itself. A right child reads a letter if the
      outer counter exceeds $\rho$ beforehand.
  \end{itemize}
  The \emph{state} of a probe is the vector of its counters, and its
  \emph{depth} is their number. Reading a letter $a$ applies an update
  map $\delta_a$ to the state. Write $\psi(W)$ for the state of the probe
  $\psi$ after reading $W$ from the zero state. The \emph{mass} of a
  state is the sum of its counters. The \emph{alphabet} of a probe
  consists of the letters named in its instructions, so its size is at
  most the depth.
\end{definition}
The probes are a design tool. The final DFA does not store their
counters. It tracks a position in one fixed sequence of state changes.

\begin{lemma}[Probe updates]\label{probe-updates}
  For every probe and every letter $a$, the update $\delta_a$ is
  injective on the set of all counter vectors. It is the identity if
  $a$ is outside the alphabet. Every update that changes the state
  increases its mass.
\end{lemma}
\begin{proof}
  Counters are only incremented, and a letter outside the alphabet
  increments none. For injectivity use induction on the depth. A counting
  probe adds a constant. For a branching probe, subtracting the known
  increment recovers the old outer counter. That counter and the letter
  $a$ determine whether the child read $a$. If so, the induction
  hypothesis recovers the old state of the child. Otherwise the child's
  state did not change.
\end{proof}

\begin{lemma}[Distinguishing and addressing]\label{probe}
  Put $D_0=3(\lfloor\log_2 m\rfloor+1)+1$.
  \begin{enumerate}
    \item For every word $\tV\ne V$ there is a probe $\psi$ of depth at
      most $D_0$ with $\psi(\tV)\ne\psi(V)$ such that $\psi(V)$ has mass
      at most $RD_0$.
    \item For every slot of $V$ there is a probe of depth at most $D_0$
      that changes state at that slot when reading $V$, such that
      $\psi(V)$ has mass at most $RD_0$.
  \end{enumerate}
\end{lemma}
\begin{proof}
  We construct, for a contiguous subword $W$ of $V$ and a word
  $\tW\ne W$, a probe $\psi$ with $\psi(\tW)\ne\psi(W)$, starting with
  $(V,\tV)$. If $W$ is empty, count any letter of $\tW$. Otherwise let
  $c$ be the descriptor of the slot given by Lemma~\ref{pivot} and write
  $W=W_1cW_2$ at that slot. If $c$ occurs different numbers of times in
  $W$ and $\tW$, count $c$. Otherwise let $\rho$ be the number of
  occurrences of $c$ in $W_1$ and split $\tW=\tW_1c\tW_2$ at occurrence
  number $\rho$ of $c$. Then $W_1\ne\tW_1$ or $W_2\ne\tW_2$. Recurse on
  such a pair and wrap the resulting probe in the branch with letter
  $c$, rank $\rho$ and the corresponding side. On both words the child
  reads exactly the chosen part, so the final states differ. On $W$ the
  outer counter ends at most at $R$. Each level therefore contributes at
  most $R$ to the mass of $\psi(V)$.

  A child subword has length $L'\le3L/4$, where $L$ is the length of
  its parent, so $2L'^3\le L^3$. Since $m^3<2^{D_0-1}$, after at most
  $D_0-1$ descents the subword is empty and a counting probe ends the
  recursion. The depth is at most $D_0$.

  For the second assertion, let $\tV$ be $V$ with the given slot deleted
  and take $\psi$ from the first assertion. If $\psi$ did not change
  state at that slot of $V$, the runs on $V$ and $\tV$ would enter
  their common suffix in the same state and finish equal.
\end{proof}

\section{Compressing a timed interval}\label{sec:trace}
By~\eqref{eq:V}, counting the passing copies with descriptor word $V$
separates the inputs, but $V$ is too long to match directly. We keep
only the reports at which a few probes change state. The main point of
this section is that the gap tests can still be evaluated on the
surviving reports.

\subsection{Traces}
\begin{definition}[Trace, trimmed]\label{def:trace}
  Let $S$ be a finite family of probes and $z$ a finite sequence of
  reports. Run every probe of $S$ on the descriptors of $z$ from its zero
  state. A report of $z$ is \emph{kept} by $S$ if at least one probe
  changes state on reading it. The \emph{trace} $\tr_S(z)$ is the
  subsequence of kept reports, with their timestamps. For a word of
  descriptors the trace is defined in the same way, without timestamps.
  A nonempty $z$ is \emph{trimmed for $S$} if its first and last reports
  are kept.
\end{definition}

\begin{lemma}[Trace invariant]\label{nested}
  Let $S'\subseteq S$ be families of probes and $z$ a sequence of
  reports.
  \begin{enumerate}
    \item Every probe in $S$ ends in the same state on $\tr_S(z)$ as
      on $z$.
    \item A report of $z$ is kept by $S'$ if and only if it belongs to
      $\tr_S(z)$ and is kept by $S'$ there. In particular
      $\tr_{S'}(\tr_S(z))=\tr_{S'}(z)$.
    \item The sequence $z$ is trimmed for $S'$ if and only if it is
      trimmed for $S$ and $\tr_S(z)$ is trimmed for $S'$.
  \end{enumerate}
\end{lemma}
\begin{proof}
  Compare the run on $z$ with the run on $\tr_S(z)$. By induction on
  the prefixes of $z$, the states of all probes in $S$ agree after each
  prefix of $z$ and the corresponding prefix of the trace. Indeed a
  discarded report changes no state, and a kept report applies the same
  updates in both runs. This proves the first assertion. It also shows
  that a probe of $S$ changes at a kept report in one run exactly when
  it changes there in the other, and a report kept by $S'$ is kept by
  $S$. This proves the second assertion. For the third, if $z$ is
  trimmed for either family, its first and last reports are kept by
  $S$ and are the first and last entries of $\tr_S(z)$. Apply the
  second assertion to them.
\end{proof}

With $S'=S$ the lemma shows that a trace is its own $S$-trace. By
Lemma~\ref{probe-updates} each kept report increases the total mass of
the probes, so
\begin{equation}\label{eq:trace-length}
  |\tr_S(z)|\le\sum_{\psi\in S}\operatorname{mass}\psi(\word(z)),
\end{equation}
where $\word(z)$ denotes the descriptor word of $z$.

\subsection{Sparse conjunctions}
\begin{lemma}[Sparse conjunction]\label{sparse}
  Let $X$ be a set of at most $M$ elements with integer weights, and
  let a finite family of tests be given, each passed by a subset of
  $X$. If the elements passing all tests have nonzero total weight,
  then some subfamily of at most $\lfloor\log_2 M\rfloor$ tests has
  the same property.
\end{lemma}
\begin{proof}
  Group the elements by their vectors of test outcomes and discard the
  groups of total weight zero. By hypothesis at least one group remains.
  We show by induction on the number $\nu\ge1$ of remaining groups that
  some set of $c$ tests with $2^c\le\nu$ has a joint passing set of
  nonzero weight. If the total weight of $X$ is nonzero, use no tests.
  Otherwise $\nu\ge2$ and two remaining vectors differ in some
  coordinate. That test splits the remaining groups into two nonempty
  sides. Apply induction to the smaller side, which has at most $\nu/2$
  groups. If the tests found there have a joint passing set of nonzero
  weight in all of $X$, keep them. Otherwise the weights of that
  passing set on the two sides are opposite and nonzero. Adding the
  splitting test restricts it to one side. Since $\nu\le M$, this
  proves the lemma.
\end{proof}

\subsection{The compression lemma}
An \emph{interval} is a nonempty block of consecutive reports on one of
the two streams. Give intervals weight $+1$ on the stream of $x$ and
$-1$ on the stream of $y$. There are at most $M=2N^2$ intervals. The
\emph{weight} of a set of intervals is the sum of the weights of its
elements. In these terms~\eqref{eq:V} says that the intervals $z$ with
$\word(z)=V$ that pass all $m-1$ gap tests have nonzero weight.

\begin{lemma}[Compression]\label{compression}
  There exist a family $S$ of probes, a nonempty descriptor word
  $U=u_1\cdots u_s$, and for each $1\le e<s$ a modulus $\mu_e$ and a
  residue $v_e$, such that the intervals $z$ with the following three
  properties have nonzero weight.
  \begin{enumerate}
    \item $z$ is trimmed for $S$.
    \item The descriptors of $\tr_S(z)$ spell $U$.
    \item The timestamps $\tau_1<\dots<\tau_s$ of $\tr_S(z)$ satisfy
      $\tau_{e+1}-\tau_e\equiv v_e\pmod{\mu_e}$ for every $1\le e<s$.
  \end{enumerate}
  Moreover, if $\cD$ denotes the union of the alphabets of the probes
  in $S$,
  \begin{equation}\label{eq:totals}
    |S|\le2+3\log_2 M,\qquad |\cD|\le |S|D_0,\qquad
    s\le |S|RD_0,\qquad 1\le\mu_e\le \Gamma .
  \end{equation}
\end{lemma}

The four classes $\cC_0,\ldots,\cC_3$ each have nonzero weight.
The auxiliary set $\cE$ lets us test gaps on a trace while allowing the
descriptor word to vary. Requiring the word to equal $V$ inside $\cE$
recovers $\cC_0$, which supplies the nonzero weight needed in Step~3.
\begin{center}\small
  \begin{tabular}{@{}ll@{}}
    $\cC_0$ & $\word(z)=V$, and $z$ passes a few gap tests $J$\\
    $\cE$ & both ends kept, prescribed $S_1$-trace letters, and selected gap tests on that trace\\
    $\cC_1$ & $z\in\cE$ agrees with $V$ on a few distinguishing probes $S_2$\\
    $\cC_2$ & $z\in\cC_1$ whose trace for $S=S_1\cup S_2$ spells $U$\\
    $\cC_3$ & $z\in\cC_2$ with adjacent trace gaps in prescribed residue classes
  \end{tabular}
\end{center}

\begin{proof}
  \emph{Step 1: few gap tests.}
  Apply Lemma~\ref{sparse} to the intervals with $\word(z)=V$ and the
  $m-1$ gap tests. It gives a set $J$ of at most $\log_2 M$ indices such
  that
  \[
    \cC_0=\{z:\word(z)=V\text{ and }z\text{ passes test }j
    \text{ for all }j\in J\}
  \]
  has nonzero weight.

  \smallskip\noindent\emph{Step 2: address the tested slots.}
  Let $K$ consist of the slots $1$ and $m$ and the slots $j,j+1$ for
  $j\in J$. For each slot in $K$ choose a probe by the second part of
  Lemma~\ref{probe}, and let $S_1$ be the family of these probes. Put
  $V_0=\tr_{S_1}(V)$. Every slot $\kappa\in K$ of $V$ is kept and
  becomes a slot $f(\kappa)$ of $V_0$. The map $f$ is increasing, and
  $f(1),f(m)$ are the ends of $V_0$.

  Let $\cE$ be the set of intervals $z$ that are trimmed for $S_1$,
  whose trace $\tr_{S_1}(z)$ has descriptor word $V_0$, and for which the
  timestamps of that trace at slots $f(j),f(j+1)$ pass test $j$ for
  every $j\in J$. If $\word(z)=V$, then $z$ is trimmed for $S_1$, its
  trace has descriptor word $V_0$, and slot $f(\kappa)$ of the trace is
  slot $\kappa$ of $z$, because the probes read only descriptors. Hence
  \[
    \cE\cap\{z:\word(z)=V\}=\cC_0 .
  \]

  \smallskip\noindent\emph{Step 3: few distinguishing probes.}
  For each descriptor word $\tV\ne V$ of an interval in $\cE$ choose a
  probe $\psi$ by the first part of Lemma~\ref{probe}. An interval
  $z\in\cE$ satisfies $\psi(\word(z))=\psi(V)$ for all these probes
  exactly when $\word(z)=V$, that is, when $z\in\cC_0$. By
  Lemma~\ref{sparse} there is a family $S_2$ of at most $\log_2 M$ of
  these probes such that
  \[
    \cC_1=\{z\in\cE:\psi(\word(z))=\psi(V)\text{ for all }\psi\in S_2\}
  \]
  has nonzero weight. Put $S=S_1\cup S_2$ and partition $\cC_1$ by the
  descriptor word of $\tr_S(z)$. Some class $\cC_2$ has nonzero weight.
  Let $U=u_1\cdots u_s$ be its word and fix an interval $z_*\in\cC_2$.

  \smallskip\noindent\emph{Step 4: describe $\cC_2$ by the trace alone.}
  By Lemma~\ref{nested} applied to $z_*$ we have $\tr_{S_1}(U)=V_0$, and
  $U$ is trimmed for $S_1$. For $\kappa\in K$ let $g(\kappa)$ be the slot
  of $U$ that becomes slot $f(\kappa)$ of $V_0$. We claim that
  \begin{equation}\label{eq:claim}
    \begin{aligned}
      \cC_2=\{z:{}& z\text{ is trimmed for }S,\ \tr_S(z)\text{ spells }U,\\
        &\text{and its timestamps at slots }g(j),g(j+1)
      \text{ pass test }j\text{ for all }j\in J\}.
    \end{aligned}
  \end{equation}
  Let $z$ be trimmed for $S$ with $\tr_S(z)$ spelling $U$. By
  Lemma~\ref{nested}, $z$ is trimmed for $S_1$, its trace $\tr_{S_1}(z)$
  spells $V_0$, and slot $f(\kappa)$ of $\tr_{S_1}(z)$ is the same report
  as slot $g(\kappa)$ of $\tr_S(z)$. Moreover every $\psi\in S_2$
  satisfies $\psi(\word(z))=\psi(U)=\psi(\word(z_*))=\psi(V)$. Thus $z$
  belongs to $\cC_2$ if and only if its timestamps at $g(j),g(j+1)$ pass
  test $j$ for all $j\in J$. Conversely every $z\in\cC_2$ is trimmed for
  $S_1$ and has $\tr_S(z)$ spelling $U$, so it is trimmed for $S$ by
  Lemma~\ref{nested}. This proves~\eqref{eq:claim}.

  Figure~\ref{fig:trace} illustrates why a test on two adjacent slots of
  $V$ can span several edges of $U$.
  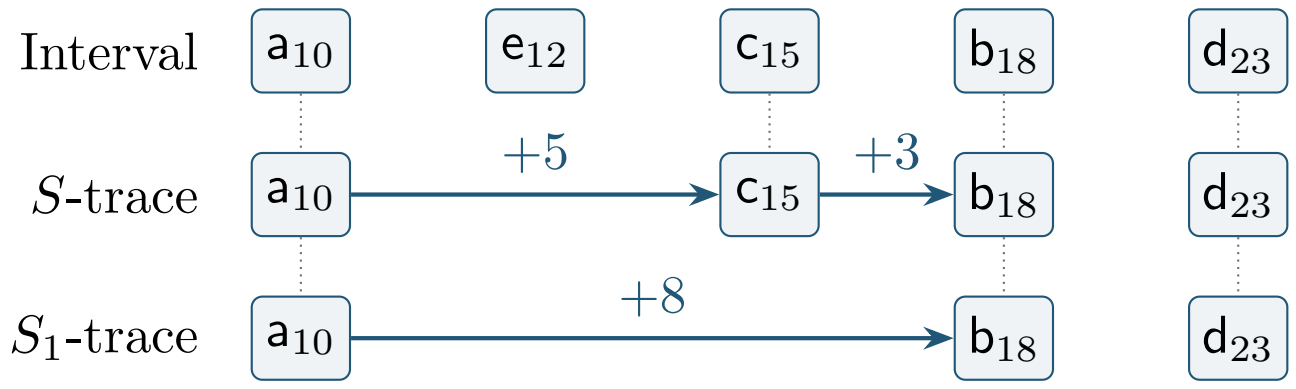
\begin{figure}[htbp]
    \centering
    \begin{tikzpicture}[x=1.55cm,y=.95cm,font=\small]
      \node[anchor=east] at (-.35,0) {Interval};
      \node[anchor=east] at (-.35,-1) {$S$-trace};
      \node[anchor=east] at (-.35,-2) {$S_1$-trace};
      \foreach \i/\c/\t in {0/a/10,1/e/12,2/c/15,3/b/18,4/d/23}
      \node[report label] (raw\i) at (\i,0) {$\mathsf{\c}_{\t}$};
      \foreach \i/\c/\t in {0/a/10,2/c/15,3/b/18,4/d/23}{
        \node[report label] (big\i) at (\i,-1) {$\mathsf{\c}_{\t}$};
        \draw[guide] (raw\i) -- (big\i);
      }
      \foreach \i/\c/\t in {0/a/10,3/b/18,4/d/23}{
        \node[report label] (small\i) at (\i,-2) {$\mathsf{\c}_{\t}$};
        \draw[guide] (big\i) -- (small\i);
      }
      \draw[move] (big0) -- node[midway,above] {$+5$} (big2);
      \draw[move] (big2) -- node[midway,above] {$+3$} (big3);
      \draw[move] (small0) -- node[midway,above] {$+8$} (small3);
    \end{tikzpicture}
    \caption{Lifting the first gap of \(V=abcd\). Let \(S_1\) count
      \(a,b,d\) separately, and let \(S\) also count \(c\).
      Subscripts are timestamps. On the displayed interval the reports
      \(a_{10},b_{18}\) have slots \(1,2\) in the \(S_1\)-trace
      and slots \(1,3\) in the \(S\)-trace. A gap test modulo \(7\)
    can use the two edge residues since \(5+3\equiv1\pmod7\).}
    \label{fig:trace}
  \end{figure}

  \smallskip\noindent\emph{Step 5: tests on adjacent slots.}
  Call the pair of slots $e,e+1$ of $U$ \emph{edge} $e$. Since $g$ is
  increasing, the spans $[g(j),g(j+1))$ for $j\in J$ are disjoint. Put
  $\mu_e=q_j$ if edge $e$ lies in the span of $j$, and $\mu_e=1$ if it
  lies in no span. Partition $\cC_2$ by the vector of residues
  $(\tau_{e+1}-\tau_e)\bmod\mu_e$ and fix a vector $(v_e)$ whose class
  $\cC_3$ has nonzero weight. Along the span of $j$ the adjacent
  differences sum to the difference of the timestamps at $g(j)$ and
  $g(j+1)$. Its residue modulo $q_j$ is therefore determined by $(v_e)$,
  and it passes test $j$ for the intervals in $\cC_3$. Hence every $z$
  with properties 1--3 of the lemma passes the tests
  in~\eqref{eq:claim}, and $\cC_3$ consists exactly of the intervals with
  properties 1--3.

  \smallskip\noindent\emph{Bounds.}
  We have $|S_1|\le2+2\log_2 M$ and $|S_2|\le\log_2 M$, and every
  alphabet has at most $D_0$ letters. For $\psi\in S_2$ we have
  $\psi(U)=\psi(V)$, as shown in Step 4. For $\psi\in S_1$ the same holds
  by Lemma~\ref{nested}, since $U$ and $V$ have the same $S_1$-trace.
  All these states have mass at most $RD_0$ by Lemma~\ref{probe}, so
  $s\le|S|RD_0$ by~\eqref{eq:trace-length} applied to $U$, which is its
  own trace. Finally $s\ge1$ because $\cC_2$ is nonempty and consists of
  trimmed intervals.
\end{proof}

In terms of $\lam$ we have $\log_2M=O(\lam)$, $R=O(\lam)$, $D_0=O(\lam)$
and $\Gamma=O(\lam)$, so
\begin{equation}\label{eq:orders}
  |S|=O(\lam),\qquad|\cD|=O(\lam^2),\qquad s=O(\lam^3),\qquad
  \mu_e=O(\lam).
\end{equation}

\section{Counting overlapping matches}\label{sec:scanner}
Fix $S$, $\cD$, $U$ and $(\mu_e,v_e)$ from Lemma~\ref{compression}.
Call an interval a \emph{match} if it has properties 1--3 of that
lemma. We first recognize one match with a scanner, then count all
matches, including those that share reports.

\subsection{The scanner}
\begin{definition}[Guard]
  For $0\le j\le s$ run the probes of $S$ on the prefix $u_1\cdots u_j$.
  The \emph{guard} $F_j$ is the set of descriptors that would change at
  least one of the resulting states.
\end{definition}

\begin{lemma}[Guards]\label{guards}
  We have $u_{j+1}\in F_j$ for $0\le j<s$ and $u_j\in F_j$ for
  $0<j\le s$.
\end{lemma}
\begin{proof}
  The first assertion holds because $U$ is its own trace. For the
  second, some probe changed state on reading $u_j$. If $u_j$ did not
  change its new state, the update $\delta_{u_j}$ of that probe would
  map two different states to the new state, contradicting
  Lemma~\ref{probe-updates}.
\end{proof}

The \emph{scanner} reads the reports of an interval in order. It starts
at stage $0$, and at stage $j$ it has filled $j$ slots of $U$.
\begin{itemize}
  \item At stage $0$ the first report must have descriptor $u_1$. The
    scanner moves to stage $1$.
  \item At stage $0<j<s$ a report with descriptor outside $F_j$ is
    skipped. A report with descriptor in $F_j$ must have descriptor
    $u_{j+1}$, and the time since the previous advance must be
    congruent to $v_j$ modulo $\mu_j$. The scanner then advances to
    stage $j+1$.
  \item At stage $s$ no further report is allowed.
\end{itemize}
The scanner \emph{accepts} the interval if no rule is violated and it
ends at stage $s$.

\begin{lemma}[Scanner]\label{scanner}
  The scanner accepts an interval if and only if the interval is a
  match.
\end{lemma}
\begin{proof}
  Suppose the scanner has reached stage $j$ by advancing on reports with
  descriptors $u_1,\dots,u_j$ and skipping the others. Skipped reports
  change no probe state, so the probes are in their states after
  $u_1\cdots u_j$, and the advances are exactly the kept reports so
  far. The next report is kept if and only if its descriptor lies in
  $F_j$. Hence, by induction, the scanner accepts if and only if the
  kept reports spell $U$, the first and last reports are kept, and the
  gaps between successive kept reports satisfy the timing tests.
\end{proof}

Only descriptors in $\cD$ can change a probe. Delete all reports with
descriptors outside $\cD$ from both streams, keeping the timestamps of
the others, and call the results the \emph{retained streams}. Both ends
of a match are kept reports and so are retained. Deleting or
reinserting the other reports changes neither the trace nor its
timestamps. Hence matches correspond bijectively to accepted intervals
of the retained streams. By Lemma~\ref{compression} the numbers of
matches on the two streams have a nonzero difference $\delta$ with
$|\delta|\le N^2$. Choose a prime $P=O(\lam)$ that does not divide
$\delta$, by Lemma~\ref{nondivisor}.

\subsection{A permutation on stages and clock values}
We turn the scanner into a family of permutations of the \emph{cells}
$(j,a)$ with stage $0\le j\le s$ and clock value $0\le a<\Gamma$. Put
$\mu_0=\mu_s=1$ and $v_0=v_s=0$. The \emph{source} is the cell $(0,0)$
and the \emph{sink} is $(s,0)$.

\smallskip\noindent\emph{Tick.}
The permutation $\sigma$ sends $(j,a)$ to $(j,(a+1)\bmod\mu_j)$ if
$a<\mu_j$ and fixes the other cells. It is applied once for each input
bit, so at stage $j$ the clock value counts time modulo $\mu_j$. Ticks
fix the source and the sink.

\smallskip\noindent\emph{Stage permutation.}
Fix a descriptor $c\in\cD$. Prescribe an \emph{advance} $j\mapsto j+1$
if $j<s$ and $c=u_{j+1}$, and a \emph{wait} $j\mapsto j$ if $0<j<s$
and $c\notin F_j$. These rules define a partial injection on the
stages. Indeed $u_{j+1}\in F_j$ excludes a wait and an advance from the
same stage, and $u_j\in F_j$ excludes an advance and a wait into the
same stage (Lemma~\ref{guards}). Extend the partial injection
arbitrarily to a permutation $\pi_c$ of $\{0,\dots,s\}$.

\smallskip\noindent\emph{Report permutation.}
Define $E_c$ on a cell $(j,a)$ as follows. If $c\in F_j$, first
exchange the clock values $v_j$ and $0$. Then move to stage $\pi_c(j)$,
keeping the clock value. This is a permutation of the cells. The
application of $E_c$ to $(j,a)$ is \emph{legal} in two cases:
\begin{itemize}
  \item $j<s$, $c=u_{j+1}$ and $a=v_j$ (a legal advance, which arrives
    at $(j+1,0)$);
  \item $0<j<s$ and $c\notin F_j$ (a wait, which fixes the cell).
\end{itemize}
No legal application arrives at the source or departs from the sink.

\smallskip\noindent\emph{Steps.}
Consider a report of a retained stream with descriptor $c$, and let $g$
be the time elapsed since the previous report of that stream, or its
timestamp if it is the first. Its \emph{step} is the permutation
$E_c\sigma^g$, with $\sigma^g$ applied first. The step is \emph{legal}
at a cell $\xi$ if the application of $E_c$ to $\sigma^g\xi$ is legal.

\begin{lemma}[Walks]\label{walks}
  An interval of a retained stream is accepted by the scanner if and
  only if the steps of its reports, applied in order to the source, are
  all legal and end at the sink.
\end{lemma}
\begin{proof}
  The first step is legal at the source exactly when its descriptor is
  $u_1$, because ticks fix the source. A legal advance enters the next
  stage with clock value $0$. If this happens at time $\tau$ and the
  stage is $j$, then after the ticks up to time $\tau'$ the clock value
  is $(\tau'-\tau)\bmod\mu_j$, since waits fix the cell. An advance at
  time $\tau'$ is therefore legal exactly when the scanner's timing test
  holds. Waits and advances match the scanner's rules, and no legal
  application departs from the sink.
\end{proof}

\subsection{Why one token suffices}
\begin{figure}[htbp]
  \centering
  \begin{tikzpicture}[x=1.18cm,y=1cm,font=\small]
    \node at (1.45,1.15) {Stage permutation on \(a\)};
    \node at (6.2,1.15) {Three successive reports};
    \foreach \i/\x in {0/0,1/1.45,2/2.9}
    \node[draw,circle,minimum size=6.5mm,inner sep=0pt] (stage\i) at (\x,0) {$\i$};
    \draw[move] (stage0) -- node[above] {$a$} (stage1);
    \draw[move] (stage1) -- node[above] {$a$} (stage2);
    \draw[-{Stealth[length=2mm]},dashed] (stage2.south)
    to[out=-90,in=-90,looseness=.65] node[midway,below] {completion edge} (stage0.south);
    \foreach \i/\x in {1/4.65,2/6.2,3/7.75}
    \node[report label] at (\x,0) {$a_{\i}$};
    \draw[thick,reportblue,decorate,decoration={brace,amplitude=4pt}]
    (4.65,.32) -- (6.2,.32) node[midway,above=4pt] {token \(0\)};
    \draw[thick,reportblue,decorate,decoration={brace,mirror,amplitude=4pt}]
    (6.2,-.32) -- (7.75,-.32) node[midway,below=4pt] {token \(2\)};
  \end{tikzpicture}
  \caption{Counting \(aa\) with all moduli equal to one. Tokens are named
    by their initial stage. Token \(0\) takes the two solid edges on
    reports \(1,2\). Token \(2\) reaches the source on the dashed edge
    at report \(1\), becomes live there, and takes the solid edges on
    reports \(2,3\). The dashed edge completes the permutation and is
  not legal.}
  \label{fig:tokens}
\end{figure}
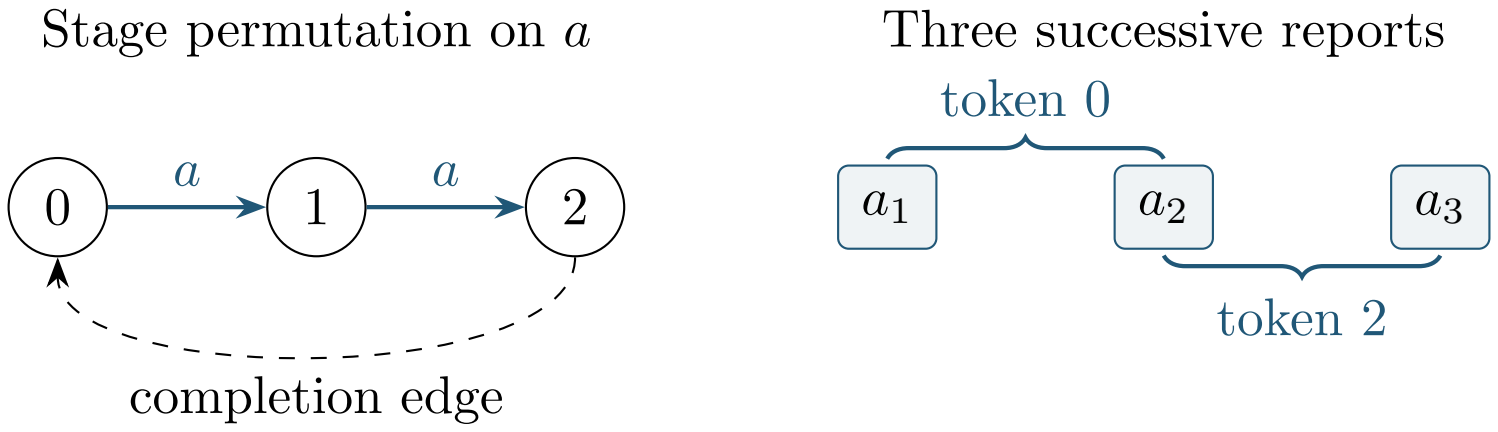

Matches can overlap. In the stream $aaa$ the word $aa$ has two matches,
and the middle report finishes one and continues the other
(Figure~\ref{fig:tokens}). A DFA cannot follow an unbounded number of
partial matches. Instead it follows one token.

Place one token in each cell and move every token by the step of each
report of a retained stream, whether or not the step is legal. Each
token has a \emph{live} flag, initially true only at the source, and a
\emph{tally} modulo $P$, initially zero. After a step, a token is live
if it is now at the source, or if it was live and its step was legal.
If it is now live and at the sink, its tally increases by one.

\begin{lemma}[Counting by initial cell]\label{tokens}
  After any prefix of a retained stream, the sum of all tallies is
  congruent modulo $P$ to the number of accepted intervals in that
  prefix. Consequently the token of some fixed initial cell has
  different final tallies on the two retained streams.
\end{lemma}
\begin{proof}
  For a cell $\xi$ let $\omega(\xi)$ be the number of suffixes of the
  prefix read so far whose steps walk legally from the source to $\xi$,
  counting the empty suffix for the source. Let a report with step $\Pi$
  arrive. A nonempty suffix ending at $\xi$ extends a suffix ending at
  $\Pi^{-1}\xi$ by a legal step, so
  \[
    \omega_{\rm new}(\xi)=[\xi\text{ is the source}]
    +[\Pi\text{ is legal at }\Pi^{-1}\xi]\,\omega(\Pi^{-1}\xi).
  \]
  The two terms cannot both be nonzero, because no legal step arrives at
  the source. By induction $\omega(\xi)\in\{0,1\}$ is the live flag of
  the token currently at $\xi$. By Lemma~\ref{walks} the accepted
  intervals ending at the current report number $\omega(\mathrm{sink})$.
  Hence each accepted interval increases exactly one tally, at its last
  report. Since $P\nmid\delta$, the sums of the tallies on the two
  streams differ modulo $P$, and so do the tallies of some token.
\end{proof}

The state of one token consists of its cell, its live flag and its
tally. This gives $(s+1)\Gamma\cdot 2P$ states.

\section{Reading the bits and bounding the states}\label{sec:states}
\subsection{The binary reader}
The DFA must produce the retained stream from the input bits. A
real report with timestamp $t$ has descriptor
$(t\bmod q_0,\,t\bmod p)$. Since $p>q_0$ are primes, this descriptor
corresponds to the \emph{phase} $t\bmod pq_0$ by the Chinese remainder
theorem. Let $\Phi$ be the set of phases of the real descriptors in
$\cD$, so $|\Phi|\le|\cD|$. The reader must detect the occurrences of
$w$ that end at a phase in $\Phi$. A prefix matcher for $w$ combined
with a phase counter would use $2k\cdot pq_0$ states. The next lemma
avoids the product.

\begin{lemma}[Reader]\label{reader}
  There is a deterministic automaton with at most
  $pq_0+(2k-1)|\Phi|$ states that reads bits and reports, after each
  bit, the current phase and whether an occurrence of $w$ ends at this
  bit with phase in $\Phi$.
\end{lemma}
\begin{proof}
  After $t$ bits let $\phi=t\bmod pq_0$. Call a prefix of $w$ of
  length $0<j<2k$ \emph{eligible} if it is a suffix of the input read
  so far and its scheduled end phase $(\phi+2k-j)\bmod pq_0$ lies in
  $\Phi$. The state consists of $\phi$ and the length $j_{\max}$ of the
  longest eligible prefix, or $0$ if there is none. For each
  $j_{\max}>0$ only $|\Phi|$ phases are possible, which gives the state
  count.

  The state determines all eligible prefixes: they are the prefixes of
  $w$ of length $j\le j_{\max}$ that are suffixes of the prefix of
  length $j_{\max}$ and have a scheduled end phase in $\Phi$. Now read a
  bit. Extending a candidate by one bit does not change its scheduled
  end phase. Hence a prefix of length $j+1\ge2$ is eligible afterwards
  if and only if the prefix of length $j$ was eligible and the bit
  equals the next letter of $w$. Likewise an occurrence of $w$ with
  end phase in $\Phi$ ends at this bit if and only if the prefix of
  length $2k-1$ was eligible and the bit is the last letter of $w$.
  The prefix of length one is tested directly. So the state and the
  bit determine the next state and the output.
\end{proof}

\subsection{The automaton}
\begin{lemma}[Assembly]\label{assembly}
  In the situation of Section~\ref{sec:scanner}, some complete DFA with
  at most
  \[
    \big(pq_0+(2k-1)|\cD|\big)\cdot(s+1)\Gamma\cdot2P
  \]
  states accepts exactly one of $x,y$.
\end{lemma}
\begin{proof}
  A state consists of a reader state and the state of the token given
  by Lemma~\ref{tokens}. If the descriptor of the special report lies
  in $\cD$, apply its step $E_c$ and the flag and tally update to the
  initial token state. On each bit, update the reader and apply the
  tick $\sigma$ to the token's cell. If the reader signals an
  occurrence of $w$ at a phase in $\Phi$, apply $E_c$ for the
  corresponding descriptor $c$, then the flag and tally update. The
  ticks between two retained reports compose to $\sigma^g$, so the
  token performs exactly the steps of the retained stream. Accept if
  the final token state equals the one reached on $x$. The tally
  differs on $y$.
\end{proof}

\subsection{Choosing the scales}
\begin{proof}[Proof of Theorem~\ref{main}]
  For $n\ge1$ put $k=h=d=\lceil n^{1/4}\rceil$. Then $d^2H\ge n$, and
  $2^{2\ell}>(n+1)^2$, as Lemma~\ref{moment} requires. The two early
  separators of Section~\ref{sec:starts} have $O(k\lam)$ states.
  Otherwise~\eqref{eq:Z} gives $\log|Z|=O(n^{1/4}\lam^2)$. Since
  $m\le2h$ and $q_0=O(\lam)$, Lemma~\ref{clock} gives
  $p=O(n^{1/4}\lam^2)$. By Lemma~\ref{assembly},~\eqref{eq:orders} and
  $P=O(\lam)$ the number of states is at most
  \[
    \underbrace{\big(pq_0+(2k-1)|\cD|\big)}_{O(n^{1/4}\lam^3)}
    \;\underbrace{(s+1)\Gamma\cdot2P}_{O(\lam^5)}
    = O(n^{1/4}\lam^8).
  \]
  The implied constants are absolute, and for $n=0$ there is no distinct
  pair.
\end{proof}

\begin{remark}[Choice of scales]
  Up to logarithmic factors the construction costs
  $k+h+\sqrt{n/(kh)}$. The product of $k$, $h$ and the square of the
  third term is $n$, so the maximum of the three is at least $n^{1/4}$
  for every choice of $k,h$. The choice above attains this exponent.
\end{remark}

\section{The Lean formalization}\label{sec:lean}
Theorem~\ref{main} is formalized in Lean~4.36 with Mathlib. The
sources are available at
\url{https://github.com/GBathie/separating_words_one_fourth}. The
result is stated using only Mathlib's \lean{DFA}, in the file
\lean{SeparatingWords/Quarter/Statement.lean}:
\begin{verbatim}
abbrev BinaryWord := List Bool
abbrev BinaryDFA (s : ℕ) := DFA Bool (Fin s)

def BinaryDFA.Accepts {s : ℕ} (M : BinaryDFA s) (word : BinaryWord) : Prop :=
  word.foldl M.step M.start ∈ M.accept

def BinaryDFA.Separates {s : ℕ} (M : BinaryDFA s) (x y : BinaryWord) : Prop :=
  (M.Accepts x ∧ ¬M.Accepts y) ∨ (M.Accepts y ∧ ¬M.Accepts x)

def QuarterPowerSeparatorBound : Prop :=
  ∃ C : ℝ, 0 < C ∧
    ∀ (n : ℕ) (x y : BinaryWord), x.length = n → y.length = n → x ≠ y →
      ∃ (s : ℕ) (M : BinaryDFA s),
        (s : ℝ) ≤ C * (n : ℝ) ^ (1 / 4 : ℝ) * (Real.log (2 * (n : ℝ) + 2)) ^ 8
          ∧ M.Separates x y
\end{verbatim}
The theorem \lean{SeparatingWords.quarter_power_separator_bound} proves
this proposition. It depends only on the axioms \lean{propext},
\lean{Classical.choice} and \lean{Quot.sound}. The following
declarations of the \lean{SeparatingWords} namespace correspond to the
steps of the paper. The formal proof may differ from the text in
details of presentation.

\begin{center}\small
  \begin{tabular}{@{}ll@{}}
    Paper argument & Lean declaration \\ \hline
    Markers, gap primes (Section~\ref{sec:starts}) & \lean{prepare}, \lean{duration_filter}\\
    Moment (Lemma~\ref{moment}) & \lean{separated_moment}\\
    Clock, pivot (Section~\ref{sec:clock}) & \lean{Quarter.harmonic_clock}, \lean{Quarter.report_word}\\
    Probes (Lemma~\ref{probe}) & \lean{Quarter.small_probe}, \lean{Quarter.address_probe}\\
    Traces (Lemma~\ref{nested}) & \lean{Quarter.trace_nested}, \lean{Quarter.trimmed_comp}\\
    Compression (Lemma~\ref{compression}) & \lean{Quarter.compile_streams}\\
    Scanner, tokens (Section~\ref{sec:scanner}) & \lean{Quarter.Scanner.walk_iff}, \lean{Quarter.FactorMachine.tally_sum}\\
    Reader, state count (Section~\ref{sec:states}) & \lean{Quarter.binary_of_trace}, \lean{Quarter.integer_bound}\\
    Theorem~\ref{main} & \lean{quarter_separator_for_every_length}
  \end{tabular}
\end{center}

\bibliographystyle{unsrt}
\bibliography{quarter-separation}

\appendix
\section{How this result was obtained}\label{app:history}
\emph{This appendix is written by the author. The rest of this
document and the Lean formalization were written by an AI system.}

\paragraph{Background.}
I have been fascinated by the separating words problem for a long time.
I have also been frustrated by recent announcements by OpenAI and
Anthropic: they have solved many open problems in mathematics and
computer science using LLMs, but every time I tried, I had no luck. I
recently got access to ChatGPT Astra~6.2, and tried again, asking it to
make progress on the separating words problem. The state of the art on
this problem was an upper bound of $O(n^{1/3}\log^7 n)$ states, due to
Chase~\cite{chase}.

I started quite simply:
\begin{quote}\small\ttfamily
  Let's make improvements on the separating words problem. For example,
  can we get O(n\^{}(1/3-eps)) states? Start with a literature search,
  make a plan. My recent paper can be a good starting point for
  reference (the half-adversarial case, not necesarily for the
  techniques).
\end{quote}
It came back claiming that it had found no improvement. Frustrating. In
my frustration, I told it
\begin{quote}\small\ttfamily
  You task is to find that improvement. Get to work, do not stop until
  you have either an improvement, or a matching lower bound.
\end{quote}
It came back telling me that it had improved the upper bound from
$O(n^{1/3}\log^7 n)$ to $O(n^{1/3}\log^2 n)$. Great, but not what I was looking for.
I countered with
\begin{quote}\small\ttfamily
  You task is now to find an improvement in the exponent: find c < 1/3.
  Get to work, do not stop until you have either an improvement, or a
  matching lower bound.
\end{quote}
It then decided to use the \texttt{/goal} command, which I did not know
about. This command asks it to attack a problem and not stop until it
is solved. I went to sleep and, to my surprise, when I came back the
next day, it had found an upper bound of $n^{2/7}$ states (ignoring
logarithmic factors), by improving the construction of Chase with new
ideas. So I gave it a new \texttt{/goal}, this time with $c < 2/7$. It
found $3/11$; I asked again, and it found $4/15$. Then I asked it to
step back and push this idea to the limit, and it gave $c = 1/4$.

I asked it to formalize the result in Lean~4, and to write a \LaTeX{}
document that explains the proof (and asked it ten times to clarify the
proof, structure it, and add figures). The Lean statement of the
theorem, reproduced in Section~\ref{sec:lean}, is short and easy to
understand. The high-level argument of this document is compelling, so
I am confident that the theorem is correct. I have not checked all the
details, though.

\end{document}